\documentclass[11pt,a4paper]{article}
\usepackage[a4paper,margin=27mm]{geometry}

\usepackage{amsmath,amssymb,amsthm}
\usepackage{fontspec}
\usepackage{enumitem}
\usepackage{comment}
\usepackage{graphicx}
\usepackage{float}
\usepackage[unicode,hidelinks]{hyperref}

\DeclareMathOperator{\Tr}{Tr}

\allowdisplaybreaks[2]
\newtheorem{proposition}{Proposition}[section]
\newtheorem{lemma}[proposition]{Lemma}
\newtheorem{theorem}[proposition]{Theorem}

\newtheorem{corollary}[proposition]{Corollary}
\theoremstyle{remark}
\newtheorem{remark}[proposition]{Remark}

\title{Equilibria and Synchronization of Quantum Oscillator Networks}
\hypersetup{pdftitle={Equilibria and Synchronization of Quantum oscillators Networks}}

\author{
	Xingwen Liu$^{1}$,
	Jianquan Lu$^{2}$,
	Jiandong Zhu$^{1*}$
	\\[2mm]
	\small $^{1}$
	School of Mathematical Sciences, Nanjing Normal University
	\\
	\small $^{2}$
	School of Mathematics, Southeast University
	\\
	\small $^{*}$ Corresponding author: zhujiandong@njnu.edu.cn
}

\date{}

\begin{document}
	\maketitle
	\begin{abstract}
		In this paper, we study networks of quantum oscillators with identical Hamiltonians based on the Lohe matrix model over a graph with nonnegative coupling weights. After factoring out the common free motion, we derive necessary and sufficient conditions for equilibria and prove that every trajectory approaches the equilibrium set when the interconnection graph is undirected. We show that, for any fixed unitary matrix $W$, the set of configurations in which each node matrix lies within spectral-norm distance \(\sqrt{2}\) of $W$ is positively invariant. Within this neighborhood, every equilibrium is a synchronization state provided the interaction digraph is strongly connected. For connected undirected graphs, every trajectory initiated in this neighborhood converges to a unique synchronization state. Compared with existing results, our conditions on initial states and graph topologies are substantially relaxed. Finally, numerical simulations are presented to validate the theoretical findings.
	\end{abstract}
	\par\medskip
	\section{Introduction and preliminaries}\label{sec:pre}

	The Lohe matrix model was introduced by M.~A.~Lohe in \cite{lohe2009} as a non-Abelian generalization of the classical Kuramoto model. It replaces the scalar phase at each node with a unitary matrix, which can be interpreted as the evolution operator of a finite-dimensional quantum oscillator. Thus this model provides a framework for studying synchronization of the networks of quantum oscillators \cite{lohe2010}.
	
	For classical phase oscillator model, the roles of coupling strength and network topology in synchronization are reviewed in \cite{dorfler2014}. Earlier studies gave critical coupling conditions for uniformly coupled oscillators \cite{dorfler2011} and synchronization criteria for weighted networks \cite{dorfler2013}.
	Related synchronization problems have been investigated for high-dimensional Kuramoto models on real unit spheres. Under uniform all-to-all coupling, order-parameter methods were used to characterize equilibria and collective behavior under attractive and repulsive interactions \cite{choi2014}. Reference \cite{zhu2013} studied identical oscillators in a rotating frame. It was proved that, on a strongly connected directed graph, every equilibrium is synchronized if all oscillator states lie in a common open hemisphere. The same work showed that, on a connected undirected graph, the system trajectory converges to a synchronized state if all initial oscillator states lie in a common open hemisphere. Subsequent work \cite{zhang2018} examined equilibria and consensus for identical oscillators under the weaker connectivity assumption that the interaction digraph contains a directed spanning tree.
	
	Further work on sphere models has addressed local exponential stability and robustness to perturbations \cite{lageman2016}.
	A matrix Riccati equation for the synchronization errors was used in \cite{zhang2019} to prove exponential synchronization under suitable initial conditions. The same approach was used to study local practical synchronization of nonidentical oscillators in \cite{zhang2022hetero}. For identical oscillators, the supremum of the exponential synchronization rates was characterized in terms of the nonzero Laplacian spectrum in \cite{peng2023}.
	
	For the Lohe matrix model, several theoretical results on synchronization over complete graphs have been established. Sufficient conditions for complete synchronization of globally coupled qubit oscillators were given in \cite{choi2015}. The analysis was extended to unitary matrices of arbitrary finite dimension in \cite{ha2016}. That work also established exponential synchronization  for oscillators with identical Hamiltonians when the initial Frobenius diameter is less than \(\sqrt{2}\).
	
	For more general weighted undirected networks, local stability of synchronized states was analyzed within a class of matrix Lie-group models \cite{deville2019}. For the delay-free Lohe matrix model with identical Hamiltonians and nonnegative coupling weights, \cite{ha2020} proved that the set of configurations with Frobenius diameter less than \(\sqrt{2}\) is positively invariant. The same work showed that if the graph is also connected and undirected, every solution starting in this set exhibits complete aggregation.
	It also points out that the same model admits a projected gradient flow formulation in the rotating frame for symmetric coupling weights.
	Further work has considered state-dependent coupling \cite{kim2020}, rectangular matrices \cite{hapark2021}, and higher-order polynomial coupling \cite{hapark2021gradient}.
	
	On some connected undirected networks, the Lohe matrix model has multiple stable states \cite{markdahl2021}, so its long-term behavior can depend on the initial configuration.
	In the study of Riemannian consensus, Reference~\cite{tron2013} showed that if all node states of a critical configuration lie in a sufficiently small common geodesic ball, then the configuration is a consensus configuration.
	Reference \cite{zhu2013} also established synchronization under the condition that all initial oscillator states lie in an open hemisphere defined by a common reference direction.
	Reference~\cite{ryoo2025} noted that using the operator norm  in place of the
	Frobenius norm can yield dimension-independent bounds for the Lohe
	matrix model.
	We ask whether a similar condition can be formulated using a single reference matrix for all initial oscillator matrices.
	
	In this paper, we study the delay-free Lohe matrix model with identical Hamiltonians and fixed nonnegative coupling weights. We first remove the common free motion by passing to a rotating frame and give a necessary and sufficient condition for equilibrium. For a fixed \(W\in\mathrm{U}(n)\), we consider configurations satisfying
	\[
	\max_i\|U_i-W\|_2<\sqrt{2},
	\]
	where \(\|\cdot\|_2\) is the spectral norm. This condition holds if and only if \((W^\dagger U_i+U_i^\dagger W)/2\) is positive definite for every \(i\).
	For each \(0<r<\sqrt{2}\), we prove that the set defined by \(\max_i\|U_i-W\|_2\leq r\) is positively invariant in the rotating frame. On a strongly connected graph,  every equilibrium satisfying \(\max_i\|U_i-W\|_2<\sqrt{2}\) is synchronized. On a connected undirected graph, every solution whose initial state satisfies this condition converges to a single synchronized state \((Q,\ldots,Q)\) for some \(Q\in\mathrm{U}(n)\). When \(W\) is allowed to depend on the initial configuration, this spectral-norm condition yields a strictly larger set of initial configurations than the initial Frobenius diameter condition \(\max_{1\le i<j\le N}\|U_i-U_j\|_F<\sqrt{2}\) in \cite{ha2020}.
	
	The rest of this article is organized as follows: Section 2 introduces the model and characterizes its equilibria in a rotating frame. Section 3 establishes dynamical properties of quantum oscillator networks. Section 4 gives two examples to illustrate the main result. Section 5 concludes this article.
	
	Let \(\mathcal G=(\mathcal V,\mathcal E,A)\) be the weighted directed graph describing the interaction network, where \(\mathcal V=\{1,\ldots,N\}\) is the vertex set, \(\mathcal E\subseteq\mathcal V\times\mathcal V\) is the edge set, and \(A=(a_{ij})\in\mathbb R^{N\times N}\) is the weighted adjacency matrix with constant entries \(a_{ij}\ge 0\). The edge set \(\mathcal E\) contains the directed edge \((j,i)\) from node \(j\) to node \(i\) if and only if \(a_{ij}>0\). Thus, \(a_{ij}\) is the weight with which node \(i\) receives information from node \(j\). We set \(a_{ii}=0\), since self-coupling terms vanish in the Lohe matrix model.
	
	Let $d_i=\sum_{j=1}^N a_{ij}$ be the weighted in-degree of
	node $i$. The graph Laplacian is defined by
	\[
	L=\operatorname{diag}(d_1,\ldots,d_N)-A.
	\]
	Its row sums are zero, so $L\mathbf{1}_N=0$, where
	$\mathbf{1}_N$ is the all-ones column vector in $\mathbb{R}^N$.
	A directed graph is strongly connected if every vertex can
	be reached from every other vertex by a directed path.
	For an undirected graph, the weights satisfy $a_{ij}=a_{ji}$.
	
	Let superscript $\dagger$ denote the conjugate transpose.
	The unitary group is defined by
	\[
	\mathrm{U}(n)
	=\{U\in\mathbb{C}^{n\times n}:U^\dagger U=I_n\},
	\]
	where $I_n$ is the $n\times n$ identity matrix.
	A configuration $(U_1,\ldots,U_N)\in\mathrm{U}(n)^N$ is called a
	\emph{synchronized state} if $U_1=\cdots=U_N$.
	For $A\in\mathbb C^{n\times n}$, the  spectral norm and the Frobenius
	norm are defined by
	\[
	\|A\|_2=\max_{\|x\|_2=1}\|Ax\|_2= \sqrt{\lambda_{\max}\!\left(A^\dagger A\right)} ,
	\qquad
	\|A\|_F=\sqrt{\Tr(A^\dagger A)},
	\]
	where $\|x\|_2$ is the Euclidean norm of a vector. For Hermitian matrices $X$ and $Y$, we write $X\succ0$
	if $X$ is positive definite, \(Y \succeq 0\) if \(Y\) is positive semidefinite and $X\succ Y$ if $X-Y$
	is positive definite.
	
	\begin{lemma}[{\cite[Corollary~4(ii)]{milgrom2002}}]
		\label{lem:one-sided-max}
		Let \(X\) denote the choice set and let the relevant parameter be
		\(t \in [0,1]\).
		Let \(f \colon X \times [0,1] \to \mathbb{R}\) denote the
		parameterized objective function. Suppose that \(X\) is a nonempty compact space, \(f(x,t)\) is upper semicontinuous in \(x\), and $f_t(x,t)$ is continuous in $(x,t)$.
		The value function \(V\) and the
		optimal choice correspondence (set-valued function) \(X^*\) are defined by
		\[
		V(t)=\sup_{x\in X} f(x,t),
		\qquad
		X^*(t)=\{x\in X\mid f(x,t)=V(t)\}.
		\]
		Then
		\[
		\begin{aligned}
			V'(t+) = \max_{x\in X^*(t)} f_t(x,t), \qquad
			t\in[0,1).
		\end{aligned}
		\]
	\end{lemma}
	
	\begin{lemma}[{\cite[Theorem 4.1.2(Toeplitz decomposition)]{horn2013}}]
		\label{Toeplitz-dec}
		Each \(A \in M_n(\mathbb C)\) can be written uniquely as $A = H + \mathbf{i}K$, where
		\[H=\frac{1}{2}(A+A^\dagger);\qquad K=\frac{1}{2\mathbf{i}}(A-A^\dagger)\]
		are Hermitian.
	\end{lemma}
	
	\section{The quantum networks model and its equilibria}\label{sec:model}
	
	Consider the Lohe matrix model on a weighted network of \(N\) oscillators. The state of the $i$th oscillator is a unitary matrix \(U_i(t)\in\mathrm U(n)\). Its dynamics are given by
	\begin{equation}\label{eq:lohe}
		\mathbf{i}\dot U_iU_i^\dagger
		= \Omega_i
		+ \frac{\mathbf{i}\kappa}{2N}
		\sum_{j=1}^{N} a_{ij}
		\bigl(U_jU_i^\dagger-U_iU_j^\dagger\bigr),
		\qquad i=1,\ldots,N,
	\end{equation}
	where $\Omega_i$ is a fixed Hermitian matrix whose eigenvalues
	are the natural frequencies of the $i$th oscillator.
	The parameter $\kappa>0$ is the
	coupling strength.
	
	Since the right-hand side of \eqref{eq:lohe} is Hermitian, \(\mathbf{i}\dot U_iU_i^\dagger\) is Hermitian, which implies that \(U_iU_i^\dagger\) is constant in time. In particular, if \(U_i(0)\in \mathrm U(n)\), then \(U_i(t)\) remains in \(\mathrm U(n)\) throughout its interval of existence. In low dimensions, for $n=1$, set $U_i=e^{-\mathbf{i}\theta_i}$ and
	$\Omega_i=\omega_i\in\mathbb{R}$ for $i=1,\ldots,N$.
	Then \eqref{eq:lohe} reduces to the classical
	Kuramoto model on the same network. For $n=2$, suppose that $U_i(0)\in\mathrm{SU}(2)$ and
	$\operatorname{tr}(\Omega_i)=0$ for every $i$.
	By suitably parametrizing $U_i$ and $\Omega_i$, the Lohe matrix
	model can be rewritten as a high-dimensional Kuramoto model
	for real four-component unit vectors on
	$S^3\subset\mathbb{R}^4$ \cite{lohe2010}.

	Multiplying \eqref{eq:lohe} on the right by $-\mathbf{i} U_i$
	and using $U_i^\dagger U_i=I_n$, we obtain:
	\begin{equation}
		\dot U_i
		= -\mathbf{i}\Omega_i U_i
		+ \frac{\kappa}{2N}\sum_{j=1}^{N} a_{ij}
		\bigl(U_j-U_iU_j^\dagger U_i\bigr),
		\qquad i=1,\ldots,N.
		\label{eq:lohe-explicit}
	\end{equation}	
	
	\begin{proposition}\label{prop:rotation}
		Assume that \(\Omega_i=\Omega\) is a Hermitian matrix for every \(i=1,\ldots,N\), and define \(V_i(t)=e^{\mathbf{i} \Omega t}U_i(t)\). Then \( V_i(t) \) satisfies
		\begin{equation}\label{eq:free}
			\dot V_i=\frac{\kappa}{2N}\sum_{j=1}^{N} a_{ij}
			(V_j-V_i V_j^\dagger V_i).
		\end{equation}
	\end{proposition}
	
	\begin{proof}
		Since \(\Omega^{\dagger} = \Omega \), we have \(U_j(t)^\dagger= (e^{-\mathbf{i} \Omega t}V_j(t))^\dagger = V_j(t)^\dagger e^{\mathbf{i} \Omega t}\).
		Thus we have
		\begin{align*}
			\dot V_i(t)&=\mathbf{i} \Omega e^{\mathbf{i} \Omega t}U_i + e^{\mathbf{i} \Omega t} \Big(-\mathbf{i}\Omega U_i
			+ \frac{\kappa}{2N}\sum_{j=1}^{N} a_{ij}
			\bigl(U_j-U_iU_j^\dagger U_i\bigr)\Big) \\
			&=\frac{\kappa}{2N}\sum_{j=1}^{N} a_{ij}
			(V_j-V_i V_j^\dagger V_i).
		\end{align*}
	\end{proof}
	In this paper, we focus on the case of identical quantum oscillators, i.e.,  \(\Omega_i=\Omega\) for \(i=1,\ldots,N\). By Proposition \ref{prop:rotation}, without loss of generality, we assume that the quantum oscillator network is
	\begin{equation}\label{eq:free2}
		\dot U_i=\frac{\kappa}{2N}\sum_{j=1}^{N} a_{ij}
		(U_j-U_i U_j^\dagger U_i).
	\end{equation}
	
	\begin{lemma}\label{lemma2.2}
		Let $U,W\in \mathrm{U}(n)$ and set
		$H=(W^\dagger U+U^\dagger W)/2$. Then
		\begin{equation}
			\|U-W\|_2<\sqrt{2}
			\quad\text{if and only if}\quad
			H\succ 0.
		\end{equation}
		Moreover, for every $r\geq 0$,
		\[
		\|U-W\|_2\leq r
		\quad\text{if and only if}\quad
		H\succeq \left(1-\frac{r^2}{2}\right)I_n.
		\]
	\end{lemma}
	
	\begin{proof}
		Since $U^\dagger W=(W^\dagger U)^\dagger$, the matrix $H$
		is Hermitian. The unitarity of $U$ and $W$ gives
		\[
		(U-W)^\dagger(U-W)=2(I_n-H).
		\]
		By the definition of the spectral norm and the Rayleigh--Ritz
		characterization of the smallest eigenvalue, we obtain
		\[
		\begin{aligned}
			\|U-W\|_2^2
			&= \max_{x\ne 0}
			\frac{\|(U-W)x\|_2^2}{x^\dagger x} \\
			&= 2\left(1-\min_{x\ne 0}
			\frac{x^\dagger Hx}{x^\dagger x}\right) \\
			&= 2\bigl(1-\lambda_{\min}(H)\bigr).
		\end{aligned}
		\]
		Thus $\|U-W\|_2<\sqrt{2}$ if and only if
		$\lambda_{\min}(H)>0$, which is equivalent to $H\succ 0$.
		
		Similarly, for $r\geq 0$, the condition $\|U-W\|_2\leq r$
		is equivalent to $\lambda_{\min}(H)\geq 1-r^2/2$, which
		holds if and only if $H\succeq (1-r^2/2)I_n$.
	\end{proof}
	
	The following theorem gives a necessary and sufficient condition for a configuration to be an equilibrium. Using Lemma \ref{lemma2.2}, it also shows that every equilibrium satisfying the spectral-norm condition is a synchronized state.
	
	\begin{theorem}\label{prop:equilibrium}
		Consider the quantum oscillator networks \eqref{eq:free2} with quantum state \(U=(U_1,\ldots,U_N)^{\mathrm{T}}\in  \mathrm{U}(n)^N \). The following statements hold:
		\begin{enumerate}[label=(\roman*)]
			\item \(U=(U_1,\ldots,U_N)^{\mathrm{T}}\) is an equilibrium of \eqref{eq:free2} if and only if, for every \(i = 1,2,\dots,N\),
			\begin{equation}\label{eq:C1}
				M_i=U_iM_i^{\dagger}U_i, ~\mathrm{or,~ equivalently,~}  U_i^\dagger M_i=M_i^\dagger U_i
			\end{equation}
			where $M_i=\sum_{j=1}^{N} a_{ij}U_j$. This condition is also equivalent to the unique matrix \(C_i\in\mathbb{C}^{n\times n}\) satisfying
			\begin{equation}\label{eq:C}
				\sum_{j=1}^{N} a_{ij}U_j=U_iC_i \qquad
			\end{equation}
			is Hermitian for every \(i=1,\ldots,N.\)
			
			\item Assume the interconnection graph is a strongly connected digraph. Then  \(U\) is an equilibrium and there exists \(W\in \mathrm U(n)\) such that  \(\|U_i-W\|_2<\sqrt{2}\) for every \(i=1,\ldots,N\)   if and only if \( U_1=U_2=\cdots=U_N\).
		\end{enumerate}
	\end{theorem}

	\begin{proof}
		(i)  Let \(M_i=\sum_{j=1}^{N}a_{ij}U_j\). Then the quantum oscillator networks \eqref{eq:free2} can be rewritten as
		\begin{equation}\label{eq:CC}
			\dot U_i= \frac{\kappa}{2N}(M_i-U_iM_i^\dagger U_i).
		\end{equation}
		So \(U=(U_1,\ldots,U_N)^{\mathrm{T}}\) is an equilibrium of \eqref{eq:free2} if and only if (\ref{eq:C1}) holds for every $i=1,2,\dots,N$.
		If (\ref{eq:C1}) holds, letting \(C_i=U_i^\dagger M_i \), we have that  \(M_i=U_iC_i\) and	\(C_i^{\dagger}=M_i^\dagger  U_i=U_i^{\dagger}M_i=C_i\).
		Conversely, if there exists $C_i$ such that $M_i=U_iC_i$ and $C_i^\dagger=C_i$, then
		\begin{equation}\label{eq:C2}
			U_i^\dagger M_i =U_i^\dagger U_iC_i =C_i=C_i^\dagger =M_i^\dagger U_i.
		\end{equation}
		(ii) The sufficiency is obvious. In the following, we prove the necessity. Suppose \(U=(U_1,\ldots,U_N)^{\mathrm{T}}\) is an equilibrium and there exists \(W\in \mathrm U(n)\) such that
		\(\|U_i-W\|_2<\sqrt{2}\).
		Define
		\begin{equation}\label{eq:Qi}
			Q_i=\sum_{j=1}^{N}a_{ij}
			(U_i-U_j)^\dagger(U_i-U_j)=\sum_{j=1}^{N}a_{ij}
			(2I_n-U_i^\dagger U_j-U_j^\dagger U_i).
		\end{equation}
		Since $a_{ij}\geq 0$, each $Q_i$ is positive semidefinite.
		Set \(d_i=\sum_{j=1}^{N}a_{ij}.	\)
		Since $U$ is an equilibrium, there is
		\(C_i=C_i^\dagger\) such that \eqref{eq:C} holds.
		Thus,
		\begin{equation}\label{eq:d}
			Q_i=2d_iI_n-C_i-C_i^\dagger
			=2(d_iI_n-C_i).
		\end{equation}
		It follows from \eqref{eq:C} and \eqref{eq:d} that
		\begin{equation}
			U_iQ_i
			=2U_i(d_iI_n-C_i)
			=2\sum_{j=1}^{N}a_{ij}(U_i-U_j).
			\label{eq:equilibrium-laplacian}
		\end{equation}
		Since the interaction graph is strongly connected, there
		exists a vector $\beta=(\beta_1,\ldots,\beta_N)^{\mathrm{T}}$
		with $\beta_i>0$ for every $i$ such that $\beta^{\mathrm{T}} L=0$.
		From \eqref{eq:equilibrium-laplacian}, it follows that
		\begin{equation}\label{eq:beta}
			\sum_{i=1}^{N}\beta_i U_iQ_i
			= 2(\beta^{\mathrm{T}}\otimes I_n)(L\otimes I_n)U
			= 2\bigl((\beta^{\mathrm{T}} L)\otimes I_n\bigr)U
			= 0.
		\end{equation}
		Letting \(H_i=(W^\dagger U_i+ U_i^\dagger W)/2\), by (\ref{eq:beta}),
		we obtain that
		\begin{equation}
			\sum_{i=1}^{N}\beta_i\operatorname{Tr}(H_iQ_i)=0.
			\label{eq:equilibrium-trace}
		\end{equation}
		Let $r=\max_{1\leq i\leq N}\|U_i-W\|_2<\sqrt{2}$ and
		$c=1-r^2/2>0$. By Lemma~\ref{lemma2.2}, $H_i\succeq cI_n$ for each \(i\).
		Since $Q_i\succeq 0$, we have
		\[
		\operatorname{Tr}\bigl((H_i-cI_n)Q_i\bigr)
		=\operatorname{Tr}\bigl(
		Q_i^{1/2}(H_i-cI_n)Q_i^{1/2}\bigr)
		\geq 0.
		\]
		Consequently, \(\Tr (H_iQ_i) \geq c\Tr( Q_i)\). Then
		\[
		0=\sum_{i=1}^{N}\beta_i\operatorname{Tr}(H_iQ_i)
		\geq c\sum_{i=1}^{N}\beta_i\operatorname{Tr}(Q_i)
		=c\sum_{i,j=1}^{N}\beta_i a_{ij}\|U_i-U_j\|_F^2
		\geq 0.
		\]
		Since \(\beta_i>0\) for each $i$, it follows that
		$U_i=U_j$ whenever $a_{ij}>0$. Therefore, we have  $U_1=\cdots=U_N$ due to the strong connectivity of the interconnection graph.
	\end{proof}
	
	\begin{remark}
		Geometrically, if \(U\) is an equilibrium, equation \eqref{eq:C} shows that, for every node \(i\), the weighted sum of its neighbors' states lies in the normal space to the unitary group \(\mathrm{U}(n)\) at \(U_i\) \cite{manton2002}.
		For a fixed \(W\in\mathrm U(n)\), the spectral-norm condition \(\max_i\|U_i-W\|_2<\sqrt2\) implies that all node matrices lie in the open hemisphere of the Frobenius sphere with pole \(W\). This provides a matrix analogue of the open hemisphere condition in the high-dimensional Kuramoto models \cite{zhu2013}, with a radius threshold of \(\sqrt2\) that is independent of the matrix dimension \(n\). When \(W\) can be chosen according to the initial configuration, the set admitted by this spectral-norm condition strictly contains the set satisfying the Frobenius diameter condition \(\max_{1\le i<j\le N}\|U_i-U_j\|_F<\sqrt2\), as shown in Remark \ref{condition compare}.
	\end{remark}
	
	\begin{corollary}
		When the graph is a tree denoted by $\mathcal{T}$, the state \(U=(U_1,\ldots,U_N)^{\mathrm{T}}\) is an equilibrium of \eqref{eq:free2} if and only if \(U_i^{\dagger}U_j=U_j^{\dagger}U_i\) for every edge \(\{i,j\}\).
	\end{corollary}
	\begin{proof}
		By the first part of Theorem \ref{prop:equilibrium}, the sufficiency is obvious. For the necessity, we first consider the edge \(\{l,k\}\) with the leaf node \(l\) and its unique neighbor \(k\).
		Let \(\mathrm{Leaf}(\mathcal{T})\) denote the set of leaves of the tree \(\mathcal{T}\). By the first part of Theorem \ref{prop:equilibrium}, we have
		\[U_lU_k^{\dagger}=U_kU_l^{\dagger}~~\forall ~l\in \mathrm{Leaf}(\mathcal{T}).\]
		Let \(\tilde M_i=\sum_{j\not\in \mathrm{Leaf}(\mathcal{T})}a_{ij}U_j\) and denote by $\tilde{\mathcal T}$ the subgraph obtained by removing all the leaves.
		Then (\ref{eq:C1}) holds for every $i\in \{1,2,\dots,N\}$ if and only if $U_i^{\dagger}\tilde{M}_i=\tilde{M}_i^{\dagger}U_i$ for every $i\in \{1,2,\dots,N\}\backslash \mathrm{Leaf}(\mathcal{T})$.
		Then, repeating the above argument completes the proof.
	\end{proof}
	
	\section{Dynamical properties of the quantum oscillator networks}\label{sec:dynamics}
	~\par
	For the quantum oscillator networks described by the Lohe matrix model, the main dynamical properties include attractiveness of the equilibrium set and synchronization. We first prove that if the initial configuration satisfies the spectral-norm condition associated with a fixed unitary matrix W, then the solution to \eqref{eq:free2} satisfies the same condition for all \(t\ge 0\).

	\begin{lemma}\label{lem:spectral-norm-invariance}
		For any given \(W\in\mathrm{U}(n)\) and \(0<\varepsilon<\sqrt{2}\) , denote 
		\[
		\mathcal S_W^\varepsilon
		=\left\{(U_1,\ldots,U_N)\in\mathrm{U}(n)^N
		\;\middle|\;
		\max_{1\leq i\leq N} \|U_i-W\|_2\le \sqrt{2}-\varepsilon
		\right\}.
		\]
Then $\max_{1\leq i\leq N} \|U_i-W\|_2$ is nonincreasing, which implies that $\mathcal S_W^\varepsilon$ is an invariant compact set for the quantum oscillator network \eqref{eq:free2}.
	\end{lemma}
	
	\begin{proof}
		Set \(V_i=W^\dagger U_i\). Then \(V_i\) is also unitary and satisfies
		\begin{equation}\label{eq:freeV}
			\dot V_i=\frac{\kappa}{2N}\sum_{j=1}^{N} a_{ij}
			(V_j-V_i V_j^\dagger V_i).
		\end{equation}
		Since \(\|U_i-W\|_2=\|V_i-I_n\|_2\), define
		\[
		G_i(t)=(V_i(t)-I_n)^\dagger(V_i(t)-I_n).\qquad
		\]
		Then
		\begin{equation}\label{eq:lambda}
			\lambda(t)=\max_{1\le i\le N}\|V_i(t)-I_n\|_2^2 =\max_{\substack{1\le i\le N\\ x\in\mathbb C^n,\ \|x\|_2=1}}
			x^\dagger G_i(t)x.
		\end{equation}
		Let \(D=\{1,\ldots,N\}\times\{x\in\mathbb C^n:\|x\|_2=1\}\) and let
		\[
		\mathcal M_t=\{(i,x)\in D:x^\dagger G_i(t)x=\lambda(t)\}.
		\]
		Since \(D\) is compact and each $G_i$ is continuously differentiable,
		by Lemma \ref{lem:one-sided-max},
		\begin{equation}\label{eq:Rder}
			\lambda'_+(t)=\max_{(i,x)\in\mathcal M_t}x^\dagger\dot G_i(t)x.
		\end{equation}
		Differentiating \(G_i\) and using \eqref{eq:freeV}, we have
		\begin{equation}\label{eq:G}
			x^\dagger\dot G_i x
			=-\frac{\kappa}{N}\sum_{j=1}^{N}a_{ij}
			\left(
			x^\dagger H_jx
			-\operatorname{Re}(x^\dagger V_iV_j^\dagger V_i x)
			\right).
		\end{equation}
		
		We first expand the second term inside the parentheses in \eqref{eq:G}.
			
		Fix \(t\) such that \(\lambda(t)= \lambda<2\),  let \( \gamma  =1-\lambda/2>0\) and \(\alpha=\sqrt{1-\gamma^2}\). For each
		node \(j\), write \(V_j=H_j+\mathbf{i}K_j\) as in Lemma \ref{Toeplitz-dec}.  Since \(V_j\) is unitary,  \(H_j^2+K_j^2=I_n\).
		 Define
		\[
		B_j=\lambda I_n-G_j.
		\]
		Since \(G_j=2I_n-2H_j\), it follows that
		\[
		H_j=(1-\lambda/2)I_n+\tfrac12B_j=\gamma I_n+\tfrac12B_j.
		\]
		Fix any \((i,x)\in\mathcal M_t\). Then \(x^\dagger B_i x=0\). Moreover, since \(B_i\succeq 0\), we have \(B_i x=0\) and
		\[H_i x=(\gamma I_n+\tfrac12B_i) x=\gamma x\]
		Set \(y=K_i x\). Thus \(V_i x=\gamma x+\mathbf{i}y\), and
		\begin{align*}
			x^\dagger V_iV_j^\dagger V_i x&=x^\dagger(H_i+\mathbf{i}K_i)(H_j-\mathbf{i}K_j)(H_i+\mathbf{i}K_i)x \\
			&=(\gamma x^\dagger+\mathbf{i}y^\dagger)(H_j-\mathbf{i}K_j)(\gamma x+\mathbf{i} y)
		\end{align*}
		Furthermore, we obtain
		\[
		\operatorname{Re}(x^\dagger V_iV_j^\dagger V_i x)
		=\gamma^2x^\dagger H_jx-y^\dagger H_jy
		+2\gamma\operatorname{Re}(x^\dagger K_jy).
		\]
		Substituting this identity into \eqref{eq:G}, we have
		\begin{equation}\label{eq:G2}
			x^\dagger\dot G_i x
			=-\frac{\kappa}{N}\sum_{j=1}^{N}a_{ij}
			\left(
			\alpha^2x^\dagger H_jx+y^\dagger H_jy
			-2\gamma\operatorname{Re}(x^\dagger K_jy)
			\right).
		\end{equation}
		We claim that
		\begin{equation}
			\|y\|_2^2=\alpha^2, \qquad H_j\succeq \gamma I_n, \qquad K_j^2\preceq \alpha^2 I_n \notag
		\end{equation}
		In fact, since \(K_j^2= I_n-H_j^2\) and \(B_j\succeq 0\),
		\begin{equation}
			\|y\|_2^2=\|K_i x\|_2^2=x^\dagger(I_n-H_i^2)x=1-\gamma^2=\alpha^2. \notag
		\end{equation}
		and
		\begin{equation}
			H_j=\gamma I_n+\tfrac12B_j\succeq \gamma I_n, \qquad
			K_j^2=\alpha^2 I_n-\gamma B_j-\tfrac14 B_j^2
			\preceq \alpha^2 I_n. \notag
		\end{equation}
		Since \(K_j\) is Hermitian, the second bound implies
		\(\|K_j\|_2\le\alpha\).
		Furthermore,
		\[
		\operatorname{Re}(x^\dagger K_jy)
		\le \|x\|_2\|K_j\|_2\|y\|_2
		\le \alpha^2.
		\]
		Since the weights \(a_{ij}\) are nonnegative, by \eqref{eq:G2}, it follows that
		\[
		x^\dagger\dot G_i x \leq -\frac{\kappa}{N}\sum_{j=1}^{N}a_{ij}(\alpha^2 \gamma+\gamma \alpha^2-2 \gamma \alpha^2)=0, \qquad (i,x)\in\mathcal M_t.\]
		Thus, $\lambda'_+(t)\leq 0$ whenever $\lambda(t)<2$.
		In particular, if $U(0)\in\mathcal{S}_W^\varepsilon$, then
		\[
		\max_i \|U_i(t)-W\|_2
		= \sqrt{\lambda(t)}
		\le \sqrt{\lambda(0)}
		\le \sqrt{2}-\varepsilon,
		\qquad t\ge 0.
		\]
		Since $U_i(t)\in\mathrm{U}(n)$ for every $i$ and all $t\ge 0$,
		it follows that $U(t)\in\mathcal{S}_W^\varepsilon$ for all
		$t\ge 0$. Moreover, $\mathcal{S}_W^\varepsilon$ is closed in
		the compact space $\mathrm{U}(n)^N$. Therefore,
		$\mathcal{S}_W^\varepsilon$ is a compact, positively invariant
		set for system~\eqref{eq:free2}.
	\end{proof}
	
	For undirected graphs, we first show that every trajectory of \eqref{eq:free2} approaches the equilibrium set and then use Lemma \ref{lem:spectral-norm-invariance} to give a sufficient condition for convergence to a synchronized state when the undirected graph is connected.
	
	\begin{theorem}\label{thm:main}
		Assume the interconnection graph is an undirected graph and the coupling strength $\kappa>0$.
		\begin{enumerate}[label=(\roman*)]
			\item For any \(U(0)\in\mathrm U(n)^N\), the trajectory  \(U(t)\) approaches equilibrium set;
			\item If the graph is connected and there exists  \(W\in\mathrm U(n)\) such that  \(\|U_i(0)-W\|_2<\sqrt{2}\) for every \( i=1,\ldots,N \), then \(U(t)\) converges to a synchronization point, that is, there exists a \(Q\in\mathrm U(n)\) such that
			\begin{equation}
				\lim_{t\to\infty}\|U_i(t)-Q\|_2=0.
				\qquad i=1,\ldots,N. \notag
			\end{equation}
		\end{enumerate}
	\end{theorem}
	
	\begin{proof}
		(i)	Let
		\begin{equation}\label{eq:energy}
			\mathcal{V}(U)
			=\tfrac14\sum_{i,j=1}^N a_{ij}\|U_i-U_j\|_F^2 \ge0.
		\end{equation}
		Expanding the squared Frobenius norm, using \(U_i^\dagger U_i=I_n\) and \(a_{ij}=a_{ji}\), we obtain
		\begin{align*}
			\mathcal{V}&=\tfrac14\sum_{i,j=1}^N a_{ij}
			\Tr\big[(U_i-U_j)^\dagger(U_i-U_j)\big]\\
			&=\tfrac n2\sum_{i,j=1}^N a_{ij}
			-\tfrac12\sum_{i,j=1}^N a_{ij}\Tr(U_i^\dagger U_j).
		\end{align*}
		We use $M_i$ and $C_i$ as defined in Theorem~\ref{prop:equilibrium}. Differentiating \(\mathcal{V}\), we have
		\[
		\mathcal{\dot V}
		=-\tfrac12\sum_{i=1}^N \Tr(\dot U_i^\dagger M_i+M_i^\dagger\dot U_i).
		\]
		Write \(S_i=C_i-C_i^\dagger\) where \(C_i=U_i^\dagger M_i\), then \(S_i^{\dagger}=- S_i\). It follows from \eqref{eq:CC} that
		\[	\dot U_i= \frac{\kappa}{2N}(M_i-U_iM_i^\dagger U_i)= \frac{\kappa}{2N} U_i (C_i-C_i^\dagger) =\frac{\kappa}{2N} U_i S_i .\]
		Then
		\[\dot U_i^\dagger M_i=\frac{\kappa}{2N} S_i^\dagger U_i^\dagger M_i= - \frac{\kappa}{2N} S_i C_i\]
		Similarly \(M_i^\dagger\dot U_i=\frac{\kappa}{2N} C_i^{\dagger} S_i \). Thus
		\begin{align}\label{eq:ediss}
			\mathcal{\dot V}
			&=-\frac{\kappa}{4N}\sum_{i=1}^N \Tr(C_i^\dagger S_i-S_iC_i) \notag\\
			&=-\frac{\kappa}{4N}\sum_{i=1}^N \Tr(S_i^\dagger S_i)\notag\\
			&=-\frac{\kappa}{4N} \sum_{i=1}^N \|C_i-C_i^{\dagger}\|_F^2 \le0 .
		\end{align}
		Thus, by LaSalle’s invariance principle, \(U(t)\) converges to \(\{U|\mathcal{\dot V}= 0\}\), which is exactly the
		equilibrium set due to \eqref{eq:ediss}.
		
		(ii)	In the following, set $r_0=\max_i\|U_i(0)-W\|_2<\sqrt{2}$ and
		$\varepsilon_0=(\sqrt{2}-r_0)/2$. Since
		$r_0<\sqrt{2}-\varepsilon_0$, the initial state belongs to
		$\mathcal S_W^{\varepsilon_0}$. By Lemma~\ref{lem:spectral-norm-invariance}, this set is
		compact and positively invariant. By the second part of
		Theorem~\ref{prop:equilibrium}, every equilibrium in
		$\mathcal S_W^{\varepsilon_0}$ is a synchronization point. By~\eqref{eq:ediss},
		 $\mathcal{\dot V}=0$ if and only if \(U\) is an equilibrium.
		LaSalle's invariance principle implies that the trajectory
		approaches the set of synchronization points in
		$\mathcal S_W^{\varepsilon_0}$.
		
		Since \(\mathcal S_W^{\varepsilon_0}\) is compact, there exists an increasing sequence \(t_k\to\infty\) such that \(U(t_k)\) converges. The preceding argument shows that its limit is a synchronization point. Thus \(U(t_k)\to(Q,\ldots,Q)\) for some \(Q\in\mathrm U(n)\).
		Choose \(k_0\) large enough that
		\[
		\max_{1\le i\le N}\|U_i(t_{k_0})-Q\|_2<\sqrt{2}.
		\]
		We apply Lemma \ref{lem:spectral-norm-invariance} with center \(Q\) starting at \(t_{k_0}\). It follows that
		\[
		0\le \max_{1\le i\le N}\|U_i(t)-Q\|_2
		\le \max_{1\le i\le N}\|U_i(t_k)-Q\|_2,
		\qquad t\ge t_k,\quad k\ge k_0.
		\]
		The right-hand side tends to zero as \(k\to\infty\). Hence \(\|U_i(t)-Q\|_2\to0\) as \(t\to\infty\) for every \(i=1,\ldots,N\).
	\end{proof}
	
	\begin{remark}
		In this theorem, the radius $\sqrt{2}$ of spectral-norm condition is the largest radius to guarantee synchronization. For every \(r>\sqrt{2}\), there exists a nonsynchronized equilibrium satisfying \(\|U_i(0)-W\|_2<r\). In fact, in the rotating frame, take $N=2$, $a_{12}=a_{21}=1$,
		$W=I_n$, $U_1=\mathbf{i}I_n$, and $U_2=-\mathbf{i}I_n$.
		Then
		\[
		\|U_1-W\|_2=\|U_2-W\|_2=\sqrt{2},
		\qquad
		\|U_1-U_2\|_2=2.
		\]
		Moreover,
		\[
		U_2-U_1U_2^\dagger U_1=0,
		\qquad
		U_1-U_2U_1^\dagger U_2=0.
		\]
		Thus $(U_1,U_2)$ is a nonsynchronized equilibrium on a connected
		undirected graph. This example also shows that convergence to a synchronized state is no longer guaranteed for any radius \(r>\sqrt{2}\).
		For any other reference matrix $Q\in\mathrm{U}(n)$, the Hermitian
		parts of $Q^\dagger U_1$ and $Q^\dagger U_2$ are negatives of each
		other. Hence the two distances to $Q$ cannot both be strictly less
		than $\sqrt{2}$.
	\end{remark}

	\begin{remark}\label{condition compare}
		For connected undirected networks, if \(W\) can be chosen according to the initial configuration, the spectral-norm condition in the
		synchronization theorem admits a strictly larger set of initial
		configurations than the Frobenius diameter condition in
		\cite[Theorem~3.1(3)]{ha2020}. Define
		\[D_F(U)=\max_{1\le i<j\le N}\|U_i-U_j\|_F, \qquad R_W(U)=\max_{1\le i\le N}\|U_i-W\|_2,\]
		and
		\[\mathcal{A}_F=\left\{(U_1,\ldots,U_N)\in\mathrm{U}(n)^N \;\middle|\; D_F(U)< \sqrt{2}\right\};\]
		\[\mathcal{A}_2=\left\{(U_1,\ldots,U_N)\in\mathrm{U}(n)^N \;\middle|\;\exists W \in \mathrm{U}(n),\ R_W(U)< \sqrt{2}\right\},\]
		then
		\[\mathcal{A}_F \subsetneq \mathcal{A}_2.\]
		
		In fact, if $D_F(U)<\sqrt{2}$, then choosing $W=U_1$ yields
		\[
		R_W(U)
		\le \max_{1\le i\le N}\|U_i-U_1\|_F
		\le D_F(U)<\sqrt{2},
		\]
where we have used \(\|\cdot\|_2\le \|\cdot\|_F\).
		Thus, if the Frobenius diameter condition holds, then the spectral-norm condition also holds.
		
		Conversely, we take
		\[
		U_1=\cdots=U_{N-1}=e^{\mathbf{i}\frac{\pi}{3}}I_n,\qquad
		U_N=e^{-\mathbf{i}\frac{\pi}{3} } I_n,\qquad W=I_n.
		\]
		Then
		\[
		R_W(U)=1<\sqrt{2},
		\qquad
		D_F(U)=\sqrt{3n}>\sqrt{2}.
		\]
		This configuration \(U\) satisfies the spectral-norm condition and violates the Frobenius diameter condition. Its spectral-norm radius about \(W\) is \(1\) for every \(n\), while its Frobenius diameter is \(\sqrt{3n}\) and grows with the matrix dimension.
	\end{remark}
	
	More generally, for unitary matrices \(A\) and \(B\), let $\theta(A,B)$ be the angle between $A/\sqrt{n}$ and
	$B/\sqrt{n}$ in the real Frobenius inner product. Then
	\[\text{cos}\ (\theta(A,B))=\frac{\text{Re}\Tr(A^\dagger B)}{n}.\]
	By the chordal distance formula for the spherical embedding of
	$\mathrm{U}(n)$ \cite{pitaval2018},  we obtain
	\[\|A-B\|_F^2 = 2n(1-\text{cos}\ (\theta(A,B))).\]
	Then
	\[
	D_F(U)<\sqrt{2}
	\quad\Longleftrightarrow\quad
	\max_{i<j}\theta (U_i,U_j)
	<2\arcsin\!\left(\frac{1}{\sqrt{2n}}\right).
	\]
	Thus, under the Frobenius diameter condition, the admissible upper bound on angle decreases as \(n\) increases.
	On the same sphere, using \( \|U_i-W\|_F^2 \le n\|U_i-W\|_2^2 \), we have
	\[
	R_W(U)<\sqrt{2}
	\quad\Longrightarrow\quad
	\max_{i}\theta (U_i,W)
	<\frac{\pi}{2}.
	\]
	Under the spectral-norm condition, all initial matrices lie in the open hemisphere with pole  \(W\) on the Frobenius sphere of
	radius $\sqrt{n}$. Moreover, the angle bound \(\pi/2\) is independent of the matrix dimension \(n\).
	
	Therefore, if \(W\) can be chosen according to initial configuration,  the spectral-norm condition admits a larger set of initial
	configurations than the Frobenius diameter condition in \cite{ha2020}.

	\section{Simulations}
	
	In this section, we give two examples to illustrate the theoretical result.
	Both examples use the same four-node weighted undirected cycle with
	coupling strength $\kappa=4$ and adjacency matrix
	\[
	A=
	\begin{pmatrix}
		0 & 1 & 0 & 0.6\\
		1 & 0 & 0.8 & 0\\
		0 & 0.8 & 0 & 1.3\\
		0.6 & 0 & 1.3 & 0
	\end{pmatrix}.
	\]
	The node matrices satisfy
	\[
	\dot U_i=-\mathbf{i}\Omega U_i+\frac{\kappa}{2N}
	\sum_{j=1}^{4}a_{ij}\bigl(U_j-U_iU_j^\dagger U_i\bigr),
	\qquad i=1,\ldots,4,
	\]
	where \(\Omega\) is the common Hermitian matrix. We write \(U_i(t)\) for the state of node \(i\) in the original frame, and \(\widetilde U_i(t)=e^{\mathbf{i}\Omega t}U_i(t)\) for its state in the rotating frame. For a reference matrix $W$,
	define
	\[
	\begin{aligned}
		R_W(t)&=\max_{1\le i\le N}\|\widetilde U_i(t)-W\|_2,\\
		D(t)&=\max_{1\le i<j\le N}\|U_i(t)-U_j(t)\|_2,\\
		D_F(t)&=\max_{1\le i<j\le N}\|U_i(t)-U_j(t)\|_F.
	\end{aligned}
	\]
	Both examples satisfy the common matrix center condition $R_W(0)<\sqrt{2}$.
	The radius $R_W(t)$ is evaluated in the rotating frame when $\Omega \ne 0$.
	The diameter $D(t)$ measures matrix synchronization.
	
	\subsection{Static and dynamic synchronization on $\mathrm{SU}(2)$}
	\label{subsec:numerical-su2}
	
	For $v=(v_x,v_y,v_z)^{\mathrm{T}}\in\mathbb{R}^3$, let
	\[
	\sigma(v)=
	\begin{pmatrix}
		v_z & v_x-\mathbf{i}v_y\\
		v_x+\mathbf{i}v_y & -v_z
	\end{pmatrix}.
	\]
	The static case uses $\Omega=0$, and the dynamic case uses
	\[
	\Omega=0.8\,\sigma\left(\frac{s}{\|s\|_2}\right),
	\qquad s=(0.55,0.45,0.71)^{\mathrm{T}}.
	\]
	The two cases have the same reference matrix and initial states:
	\[
	W=\exp\!\left[-\mathbf{i}\sigma\bigl((0.18,-0.22,0.12)^{\mathrm{T}}\bigr)\right],
	\qquad
	U_i(0)=W\exp\!\left[-\mathbf{i}\sigma(v_i)\right],
	\]
	where $v_1,\ldots,v_4$ are the columns of
	\[
	\begin{pmatrix}
		0.45 & -0.38 & 0.37 & -0.35\\
		-0.10 & -0.31 & 0.37 & 0.41\\
		0.26 & 0.19 & -0.31 & -0.18
	\end{pmatrix}.
	\]
	The initial radius and diameters are
	\[
	\begin{aligned}
		R_W(0)&\approx0.5989<\sqrt{2},\\
		D(0)&\approx1.0696<\sqrt{2},\\
		D_F(0)&\approx1.5126>\sqrt{2}.
	\end{aligned}
	\]
	
	Thus, this initial configuration satisfies our
	spectral-norm radius condition but does not satisfy
	the Frobenius diameter condition in
	\cite[Theorem~3.1(3)]{ha2020}.
	
	For visualization, each matrix $U_i(t)$ is mapped to the Bloch vector
	$b_i(t)$ defined by
	\[
	\psi_i(t)\psi_i(t)^\dagger
	= \frac{I_2+\sigma(b_i(t))}{2},
	\qquad
	\psi_i(t)=U_i(t)e_1,\quad e_1=(1,0)^{\mathrm{T}}.
	\]
	Different unitary matrices can give the same Bloch vector, so we use
	$D(t)$ to measure matrix synchronization. The corresponding solutions satisfy
	\[
	U_i^{\mathrm{dyn}}(t)
	= e^{-\mathbf{i}\Omega t} U_i^{\mathrm{stat}}(t).
	\]
	The common unitary factor preserves all pairwise spectral-norm
	distances, so both simulations have the same $D(t)$.
	
\begin{figure}[H]
		\centering
		\includegraphics[
		width=\linewidth,
		height=0.32\textheight,
		keepaspectratio
		]{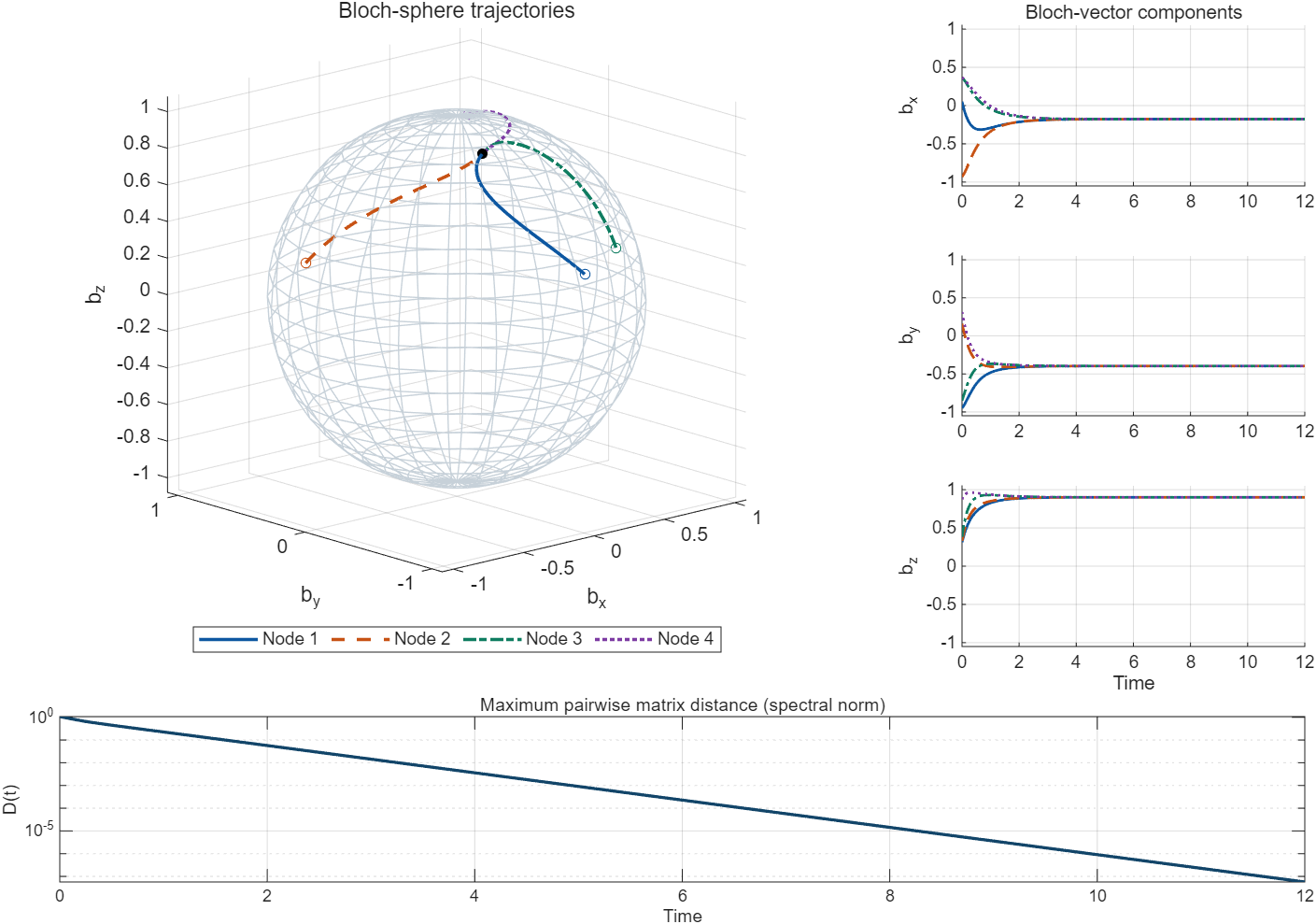}
		\caption{Static synchronization on $\mathrm{SU}(2)$ with zero free
			frequencies.}
		\label{fig2}
	\end{figure}

\begin{figure}[H]
		\centering
		\includegraphics[
		width=\linewidth,
		height=0.32\textheight,
		keepaspectratio
		]{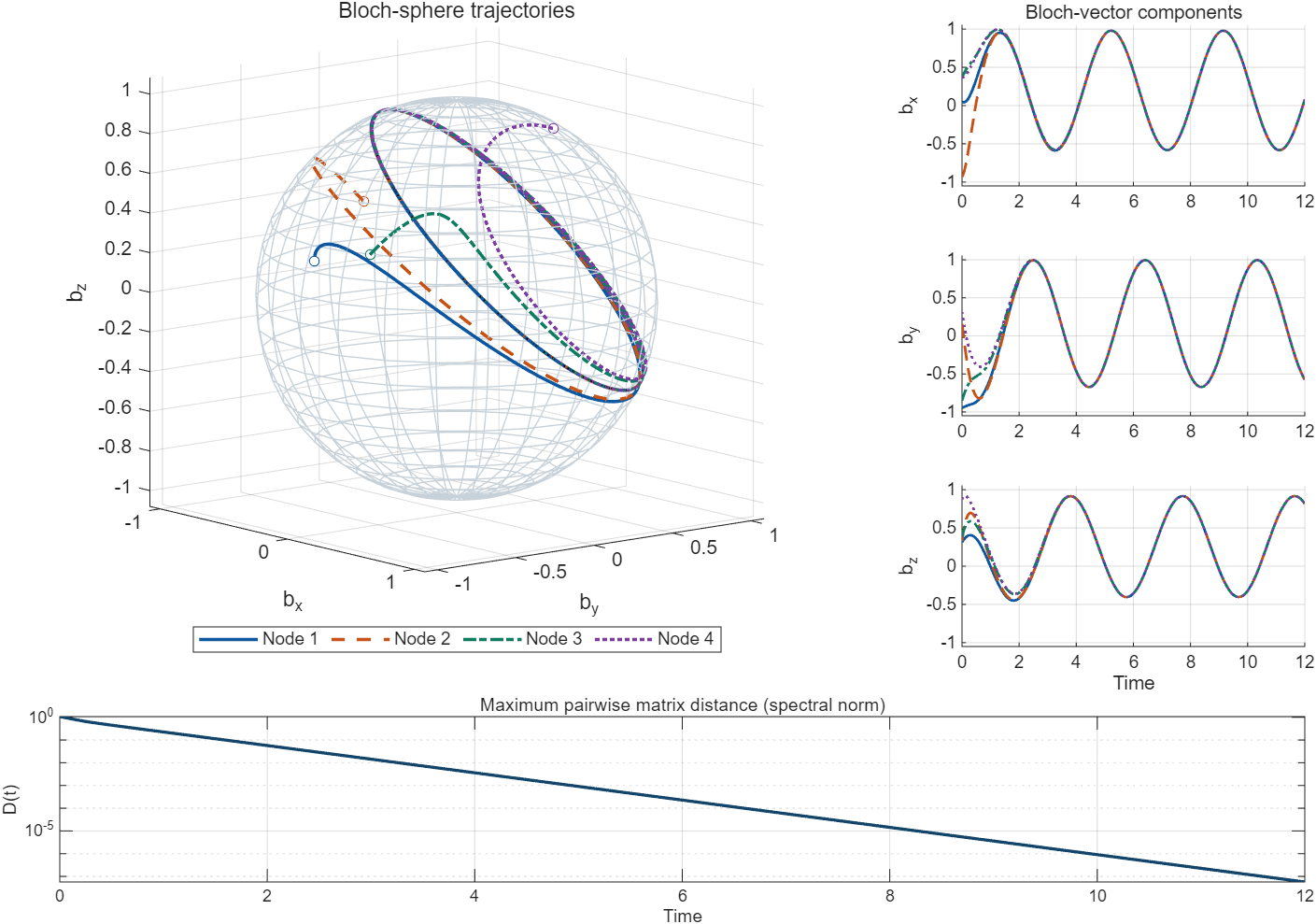}
		\caption{Dynamic synchronization on $\mathrm{SU}(2)$ with a common
			nonzero frequency matrix.}
		\label{fig3}
	\end{figure}

	Figures~\ref{fig2} and~\ref{fig3} illustrate
	static and dynamic synchronization, respectively. In the static case ($\Omega=0$), Figure~\ref{fig2} shows that the Bloch-vector trajectories converge to a common point on the unit sphere. In the dynamic case, Figure~\ref{fig3} shows that the Bloch-vector trajectories approach a common periodic
	orbit. The decay
	of $D(t)$ toward zero illustrates matrix synchronization in both cases.
	
	\vspace{0.3\baselineskip}

	\subsection{Synchronization on \(\mathrm{U}(3)\)}
	\label{subsec:numerical-u3}
	
\begin{figure}[H]
		\centering
		\includegraphics[
		width=\linewidth,
		height=0.32\textheight,
		keepaspectratio
		]{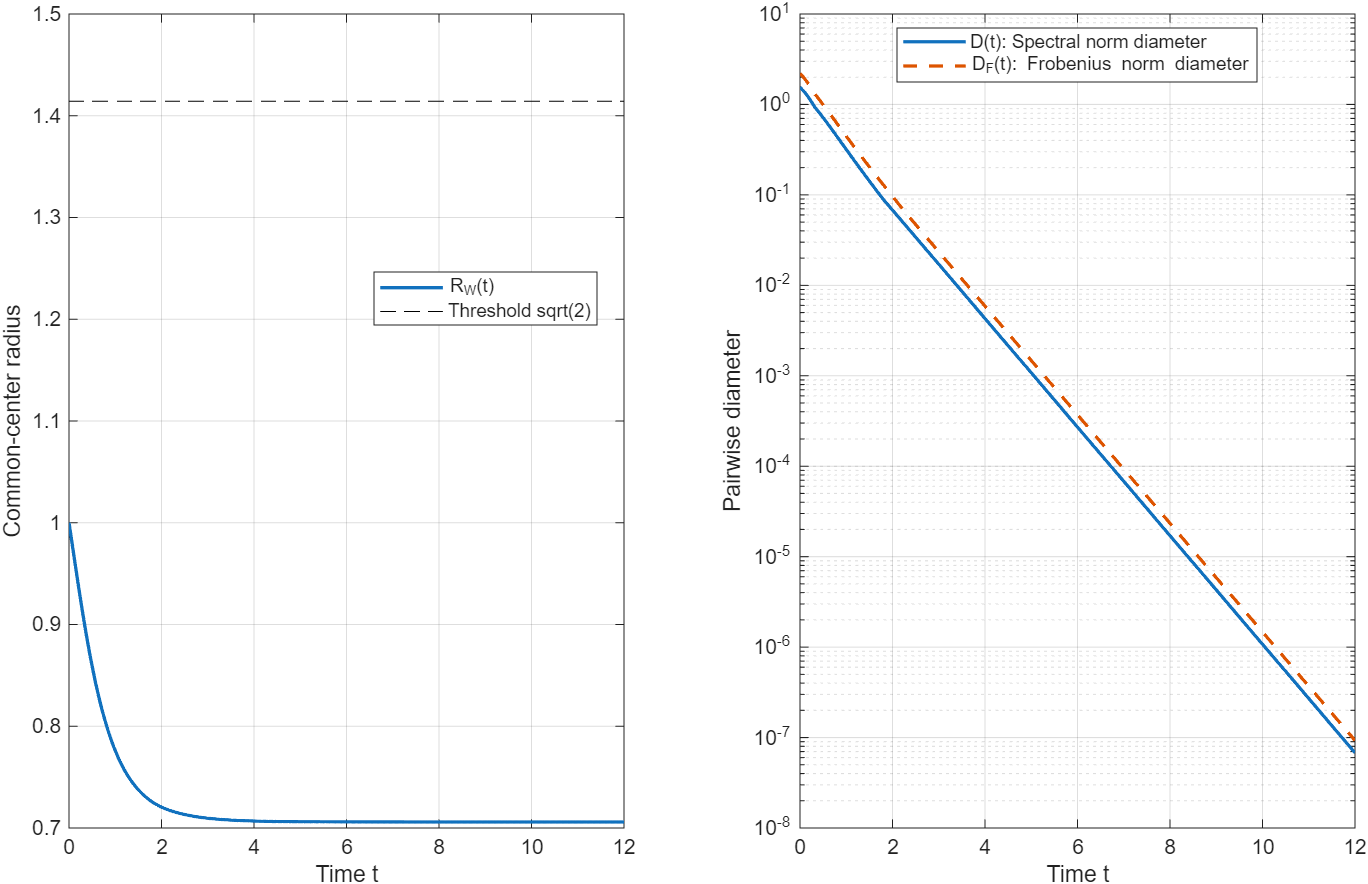}
		\caption{Synchronization on $\mathrm{U}(3)$. Left: spectral norm radius $R_W(t)$ and
			the threshold $\sqrt{2}$. Right: spectral-norm diameter $D(t)$
			and Frobenius diameter $D_F(t)$ on a logarithmic scale.}
		\label{fig4}
	\end{figure}

\begin{figure}[!htbp]
		\centering
		\includegraphics[width=\linewidth]{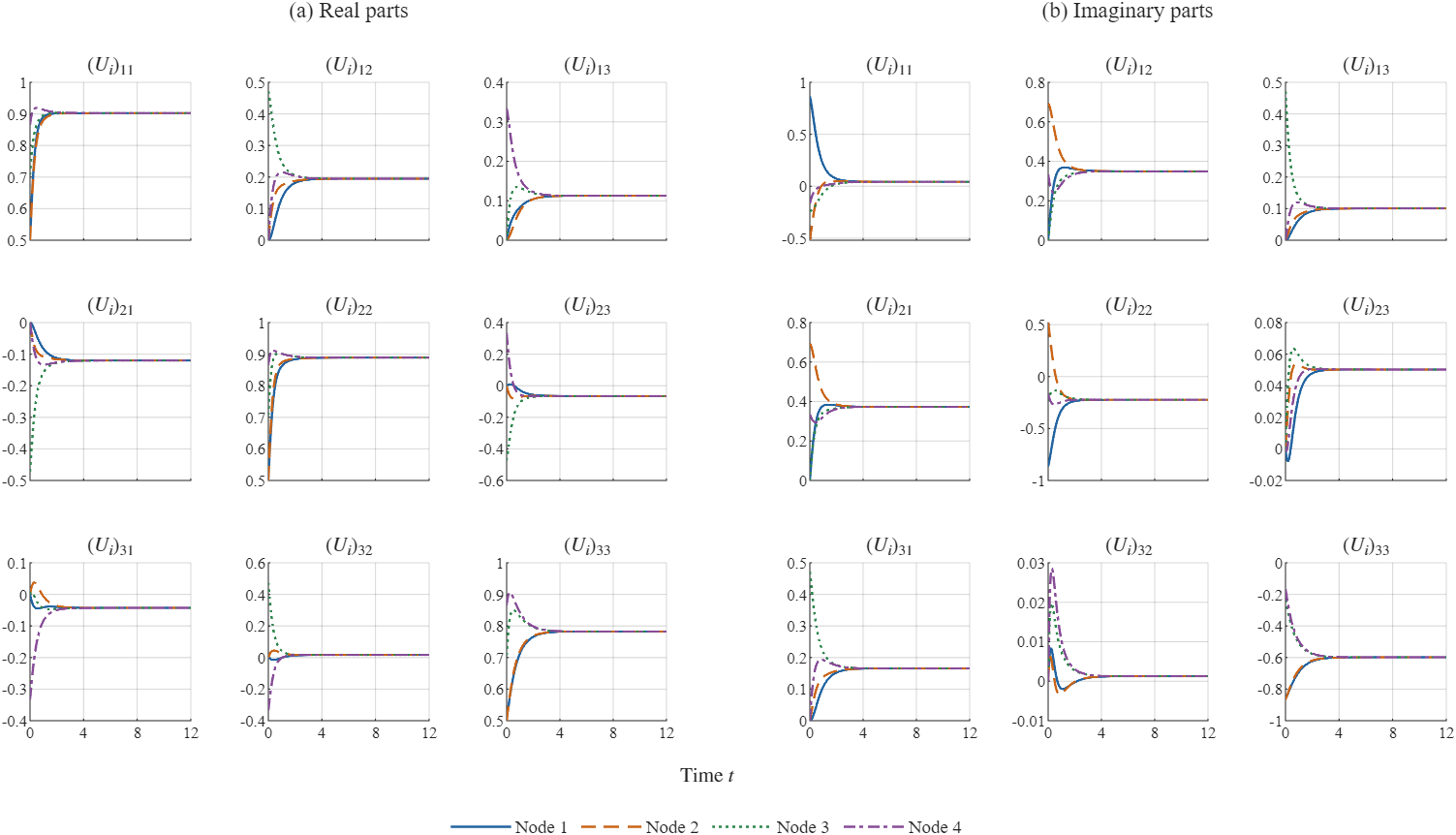}
		\caption{Componentwise synchronization on $\mathrm{U}(3)$.
			Left: Time evolution of the real parts of the matrix entries.
			Right: Time evolution of the imaginary parts of the matrix entries. Each panel compares one component
			across the four nodes.}
		\label{fig:u3-components}
	\end{figure}

	Set $\Omega=0$ and $W=I_3$. In this example, we choose the vectors
	\[
	\begin{aligned}
		v_1&=(1,0,0)^{\mathrm{T}}, & v_2&=(1,2,0)^{\mathrm{T}},\\
		v_3&=(1,\mathbf{i},1)^{\mathrm{T}}, & v_4&=(1,1,\mathbf{i})^{\mathrm{T}},
	\end{aligned}
	\]
	and set
	\[
	(\theta_1,\theta_2,\theta_3,\theta_4)
	=\left(\frac{\pi}{3},\frac{\pi}{3},\frac{\pi}{4},\frac{\pi}{6}\right).
	\]
	For each node, define
	\[
	P_i=\frac{v_i v_i^\dagger}{v_i^\dagger v_i},
	\qquad
	U_i(0)=e^{\mathbf{i}\theta_i}P_i+
	e^{-\mathbf{i}\theta_i}(I_3-P_i).
	\]
	Since $P_i$ is an orthogonal projection of rank one, $U_i(0)$ is
	unitary and $\det U_i(0)=e^{-\mathbf{i}\theta_i}$. The six pairwise
	commutators of the initial matrices are nonzero. The initial
	configuration satisfies
	\[
	\begin{aligned}
		R_W(0)&=1<\sqrt{2},\\
		D(0)&\approx1.5492>\sqrt{2},\\
		D_F(0)&\approx2.1909>\sqrt{2}.
	\end{aligned}
	\]
	This configuration satisfies the spectral-norm radius condition even though
	both pairwise diameters exceed $\sqrt{2}$.
	Figure~\ref{fig4} shows that $R_W(t)$ stays below
	$\sqrt{2}$ and that both $D(t)$ and $D_F(t)$ decrease.
	Figure~\ref{fig:u3-components} shows that the corresponding entries
	of the four node matrices converge to a common limit.
	
	\section{Conclusion}
	In this paper, we have investigated the synchronization of networks of quantum oscillators governed by the Lohe matrix model. By factoring out the common free motion, we derived necessary and sufficient conditions for equilibria and rigorously proved that every trajectory asymptotically approaches the equilibrium set whenever the interconnection graph is undirected. A key contribution is the identification of a positively invariant neighborhood, defined by a spectral-norm distance of \(\sqrt{2}\) 
	from any fixed unitary matrix, within which all equilibria are synchronization states for strongly connected interaction digraphs. For connected undirected graphs, we further established that every trajectory initiated in this neighborhood converges to a unique synchronization state. Notably, our results substantially relax the existing requirements on both initial configurations and graph topologies. The validity of our theoretical findings has been confirmed through numerical simulations. Future work may extend these results to directed interconnection graphs and derive quantitative estimates of synchronization rates.	
	
\end{document}